\documentclass[aps,prl,reprint,preprintnumbers,groupedaddress,nofootinbib,floatfix,
  superscriptaddress,nolongbibliography]{revtex4-2}
\usepackage{amsmath,amssymb,graphicx,xcolor}
\usepackage[protrusion=false]{microtype}
\usepackage[colorlinks=true,citecolor=red,linkcolor=black,urlcolor=black]{hyperref}
\usepackage{xspace,orcidlink,multirow}
\newcommand{\neff}{\ensuremath{N_{\rm eff}}\xspace}
\newcommand{\yp}{\ensuremath{Y_{\rm P}}\xspace}
\newcommand{\Trh}{\ensuremath{T_{\rm RH}}\xspace}
\newcommand{\Tstop}{\ensuremath{T_{\rm stop}}\xspace}
\newcommand{\MeV}{\ensuremath{{\rm MeV}}\xspace}
\newcommand{\keV}{\ensuremath{{\rm keV}}\xspace}
\newcommand{\orcid}[1]{\,\orcidlink{#1}}
\newcommand{\nudsmc}{\ensuremath{\nu}\textsc{Dsmc}\xspace}

\newcommand{\phead}[1]{\textbf{\textit{#1.}}\ }
\begin{document}
\microtypesetup{expansion=false}
\preprint{CERN-TH-2026-351}
\title{Neutrino self-refraction erases flavor imbalances before big bang nucleosynthesis}
\author{Maksym~Ovchynnikov\orcid{0000-0001-7002-5201}}
\email{maksym.ovchynnikov@cern.ch}
\affiliation{Theoretical Physics Department, CERN, 1 Esplanade des Particules, CH-1211 Geneva 23, Switzerland}
\hypersetup{pdftitle={Neutrino self-refraction erases flavor imbalances before big bang nucleosynthesis},
 pdfauthor={Maksym Ovchynnikov}}

\begin{abstract}
Nonstandard cosmological scenarios at MeV temperatures generically leave the three neutrino flavors unequally populated. This flavor imbalance is crucial for the evolution of cosmic neutrinos and for big-bang nucleosynthesis. Studies of dense neutrino gases showed that neutrino self-refraction makes a flavor imbalance unstable to tiny perturbations that are anisotropic in momentum space. These grow until pair conversion erases the imbalance. We show that in nonstandard cosmological scenarios, pair conversion erases most of the imbalance down to photon temperatures between 0.2 and $1\,\MeV$, depending on the size of the imbalance. In this regime, pair conversion largely removes the flavor imbalance as a degree of freedom through which these scenarios affect the early Universe. This leads to much tighter constraints, as we illustrate considering scenarios of late reheating and dark sectors coupled exclusively to the third neutrino mass eigenstate.
\end{abstract}

\maketitle

Big-bang nucleosynthesis (BBN) and the cosmic microwave background (CMB) test nonstandard cosmological scenarios that change the number, energy, or flavor content of neutrinos at MeV temperatures~\cite{Pospelov:2010hj}. Examples include decaying or evaporating relics~\cite{Dolgov:2000jw,Dolgov:2003sg,Ruchayskiy:2012si,Sabti:2020yrt,Boyarsky:2020dzc,Brdar:2020quo,Mastrototaro:2021wzl,Rasmussen:2021kbf,Chen:2024cla,Kanzaki:2007pd,Boyarsky:2021yoh,Hambye:2021moy,Akita:2024nam,Akita:2024ork,Bianco:2025boy,EscuderoAbenza:2026dqx,Reno:1987qw,Kohri:2001jx,Kawasaki:2004qu,Kawasaki:2017bqm,Hufnagel:2017dgo,Hufnagel:2018bjp,Fradette:2018hhl,Depta:2020wmr,EscuderoAbenza:2025tsi,Jung:2025dyo,Bianco:2026dvc,Cline:2026lba,Acharya:2020jbv,Keith:2020jww}, light particles coupled to neutrinos~\cite{Escudero:2019gvw,EscuderoAbenza:2020egd,Escudero:2021rfi,Chang:2024mvg,Escudero:2019gzq,Boehm:2013jpa,Nollett:2014lwa,Escudero:2018mvt,Sabti:2019mhn}, late reheating~\cite{Kawasaki:1999na,Kawasaki:2000en,Giudice:2000ex,Gelmini:2004ah,Hannestad:2004px,Ichikawa:2005vw,deSalas:2015glj,Hasegawa:2019jsa,Hasegawa:2020ctq,Barbieri:2025moq,Akita:2026sqe}, and primordial lepton asymmetries~\cite{Dolgov:2002ab,Escudero:2022okz,Froustey:2024mgf,Domcke:2025lzg,Domcke:2025jiy,Tran:2026pme,Froustey:2026khi}.

The resulting bounds depend on the flavor content of the neutrinos. Of the three flavors, only electron neutrinos and antineutrinos participate in the weak reactions that interconvert neutrons and protons and set the primordial helium abundance $\yp$. They also exchange energy with electrons and positrons through charged as well as neutral currents, whereas muons and taus are absent from the plasma at these temperatures. The flavor content thus shapes both the abundances of light elements and the effective number of relativistic species, \neff~\cite{Ganguly:2025mdi}.

Some calculations assume equal flavor populations~\cite{Escudero:2018mvt,Escudero:2019gzq,EscuderoAbenza:2020cmq,Escudero:2019gvw,Boehm:2013jpa,Nollett:2014lwa,Sabti:2019mhn,Boyarsky:2020dzc}. Others distinguish the three flavors but assume an isotropic neutrino gas~\cite{Escudero:2025kej,Gariazzo:2019gyi,Akita:2020szl,Froustey:2020mcq,Bennett:2020zkv,Ovchynnikov:2024xyd,Ihnatenko:2025kew,Kawasaki:1999na,Kawasaki:2000en,Hannestad:2004px,Ichikawa:2005vw,deSalas:2015glj,Hasegawa:2019jsa,Hasegawa:2020ctq,Barbieri:2025moq,Akita:2026sqe,Dolgov:2000jw,Sabti:2020yrt,Mastrototaro:2021wzl,Rasmussen:2021kbf,Ovchynnikov:2024rfu,Akita:2026xwu,Akita:2026gee}. They average oscillations over their phases or evolve the full flavor density matrices. Vacuum oscillations conserve the number of neutrinos in each mass state and generally leave unequal flavor populations.\footnote{After averaging over oscillation phases, the survival probability of an injected $\nu_e$ is $\sum_k|U_{ek}|^4\simeq0.55$~\cite{Esteban:2024eli}.}

At first order in the Fermi constant $G_F$, isotropic calculations include neutrino self-refraction through lepton asymmetries~\cite{Dolgov:2002ab,Froustey:2024mgf}. They miss an instability that can arise even when neutrinos and antineutrinos of each flavor have identical spectra. In a dense gas with unequal flavor populations, self-refraction can amplify tiny anisotropic perturbations and trigger pair conversion $\nu_\alpha\bar\nu_\alpha\to\nu_\beta\bar\nu_\beta$~\cite{Raffelt:2007yz}.

We quantify the flavor imbalance by
\begin{equation}
g=\max_\alpha\left|\frac{n_\alpha}{n}-\frac13\right|,
\label{eq:g}
\end{equation}
where $n_\alpha$ is the combined number density of neutrinos and antineutrinos of flavor $\alpha$ and $n=\sum_\alpha n_\alpha$.

During standard neutrino decoupling, $e^\pm$ heat $\nu_e$ and $\bar\nu_e$ more than the other flavors. Solving the quantum kinetic equations for two directions of motion, Ref.~\cite{Hansen:2020vgm} found that pair conversion largely erases this imbalance down to a photon temperature of about $1\,\MeV$.

However, even without self-refraction, $g\simeq2.7\times10^{-4}$ after $e^+e^-$ annihilation~\cite{Akita:2020szl}. Erasing this tiny imbalance has little effect on standard BBN.

In nonstandard scenarios, isotropic calculations give imbalances as large as $g\sim0.1$ at the onset of nucleosynthesis. How much pair conversion changes the cosmological bounds remains unknown.

\begin{figure*}[t!]
\centering
\includegraphics[width=0.46\textwidth]{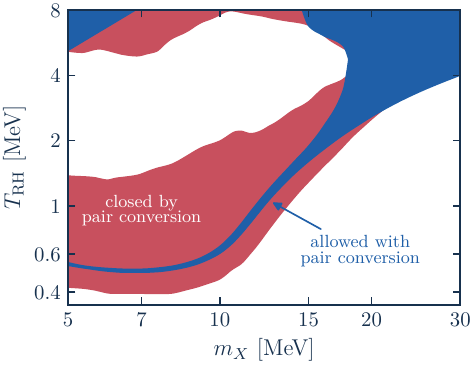}\hspace{0.05\textwidth}
\includegraphics[width=0.46\textwidth]{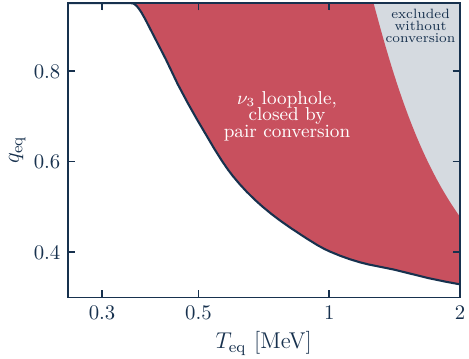}
\caption{Parameter space of scenarios with late reheating~\cite{Akita:2026sqe} (left) and a dark sector that cools $\nu_3$~\cite{Giovanetti:2024orj} (right). Pair conversion excludes the red regions. Left, a scalar of mass $m_X$ decays into $e^+e^-$ and neutrinos. BBN and the CMB allow the reheating temperatures \Trh in red and blue when the branching ratios vary freely. Only the blue region remains allowed for equal flavor populations (95\% confidence). The white region is excluded for all branching ratios. Right, $T_{\rm eq}$ is the neutrino temperature at equilibration with the dark sector, evaluated without cooling. For coupling to $\nu_3$ alone, $q_{\rm eq}$ is the fraction of their combined energy in the dark sector at equilibrium. BBN excludes the gray region even without pair conversion. With conversion, only the white region below the line remains allowed ($2\sigma$).}
\label{fig:consequences}
\end{figure*}

In this study, we solve the quantum kinetic equations for a broad range of nonstandard cosmological scenarios, resolving all three neutrino flavors and the directions of motion. We find that pair conversion erases most of the flavor imbalance down to photon temperatures of a few hundred keV. The temperature below which conversion becomes incomplete depends mainly on the size of the imbalance. Pair conversion thus affects most of these nonstandard scenarios. Examples of the effect on particular scenarios are illustrated in Fig.~\ref{fig:consequences}.

The Supplemental Material (SuM)~\cite{Ovchynnikov:2026sm} describes the scenarios, the calculations of pair conversion, and the bounds in Fig.~\ref{fig:consequences}.\nocite{Esteban-Pretel:2007jwl,Pitrou:2018cgg,Blas:2011rf}

\phead{Origin of the instability} Self-refraction amplifies flavor coherences on a time scale much shorter than a Hubble time. Neglecting cosmological redshift on this scale, we write the evolution of neutrinos of energy $E$ moving along $\mathbf v$ as~\cite{Sigl:1993ctk}
\begin{equation}
\begin{aligned}
i\,\partial_t\varrho_{E,\mathbf v}&=\big[\Omega_E+X_{\mathbf v},\,\varrho_{E,\mathbf v}\big]+i\,\mathcal C_{E,\mathbf v},\\
X_{\mathbf v}&=\sqrt2\,G_F\!\int\! d\Gamma'\,(1-\mathbf v\cdot\mathbf v')\,(\varrho'-\bar\varrho'),
\end{aligned}
\label{eq:qke}
\end{equation}
where $\varrho$ is the $3\times3$ flavor density matrix and $\bar\varrho$ the transposed density matrix for antineutrinos. The diagonal elements give occupations and the off-diagonal elements flavor coherences. The propagation states diagonalize the sum $\Omega_E$ of the vacuum and thermal terms. The term $\mathcal C$ describes collisions. The self-refraction potential $X_{\mathbf v}$ includes all neutrinos and antineutrinos, with $d\Gamma'=d^3p'/(2\pi)^3$.

For an initially decohered gas with identical neutrino and antineutrino spectra, $X_{\mathbf v}=0$. The stability of this state depends on $g$ and on the ratio of the self-refraction strength $\mu$ to the vacuum oscillation frequency $\omega$. We evaluate $\omega$ at the mean energy $\langle E\rangle$ and estimate the growth rate $\kappa$ in a dense gas from
\begin{equation}
\mu=\sqrt2\,G_F\,n,\qquad \omega=\frac{|\Delta m^2_{31}|}{2\langle E\rangle},\qquad \kappa\simeq\sqrt{2g\,\omega\mu}.
\label{eq:rates}
\end{equation}

Small coherences $\epsilon$ that vary with direction induce off-diagonal elements of $X_{\mathbf v}$ in the propagation basis. These in turn amplify the unstable coherences as $e^{\kappa t}$~\cite{Kostelecky:1994dt,Hannestad:2006nj,Raffelt:2007yz}.

Neutrinos produced at random times acquire different oscillation phases. Averaging over $N$ uncorrelated phases leaves a residual coherence $\epsilon\sim N^{-1/2}$. At a photon temperature $T=0.3\,\MeV$ in standard cosmology, a Hubble volume contains $N\sim10^{66}$ neutrinos and antineutrinos. Even a seed this small, $\epsilon\sim10^{-33}$, reaches the nonlinear regime in $\ln(1/\epsilon)\simeq76$ growth times.

The potential $X_{\mathbf v}$ is linear in $G_F$. The weak collision rate of an electron neutrino of energy $E$ is $\Gamma\simeq1.3\,G_F^2T^4E$. During radiation domination, the Hubble rate is $H\simeq5.4\,T^2/M_{\rm Pl}$. For a thermal density and $\langle E\rangle\simeq3.15T$, Eq.~\eqref{eq:rates} gives
\begin{equation}
\begin{aligned}
\frac{\kappa}{H}&\simeq2\times10^{6}\left(\frac{g}{10^{-4}}\right)^{\!1/2}\frac{1\,\MeV}{T},\\
\frac{\kappa}{\Gamma}&\simeq\frac{5\,{\rm TeV}}{E}\left(\frac{g}{10^{-4}}\right)^{\!1/2}\left(\frac{1\,\MeV}{T}\right)^{\!3}.
\end{aligned}
\label{eq:ratios}
\end{equation}
Growth outpaces scattering for $E<E_{\rm c}$, where $\Gamma(E_{\rm c})=\kappa$. Reaching the nonlinear regime within one mean collision time requires $E<E_{\rm c}/\ln(1/\epsilon)$. At $T=2\,\MeV$ and $g=0.01$, extrapolating Eq.~\eqref{eq:ratios} gives $E_{\rm c}\sim6\,{\rm TeV}$. At $E\lesssim80\,{\rm GeV}$, even a seed of $10^{-33}$ can grow by 76 e-folds within one mean collision time.

We leave higher energies for future work. We expect an already developed instability to convert newly injected neutrinos without another period of exponential growth.

\phead{Calculation of pair conversion} Unequal flavor injection and preferential heating of $\nu_e$ and $\bar\nu_e$ by $e^\pm$ occur in a broad range of nonstandard scenarios. We study both mechanisms in late reheating~\cite{Akita:2026sqe} and relic decays during radiation domination.

We first compute the spectra without pair conversion using neutrino direct simulation Monte Carlo (\nudsmc)~\cite{Ovchynnikov:2024rfu,Ihnatenko:2025kew,Akita:2026xwu}. Growth outpaces expansion even when the decaying scalar dominates the energy density. The separation of time scales in Eq.~\eqref{eq:ratios} lets us solve Eq.~\eqref{eq:qke} at fixed photon temperature without collisions or expansion. We test this approximation by including collisional damping and expansion during gradual injection.

\begin{figure*}[t!]
\centering
\includegraphics[width=0.485\textwidth]{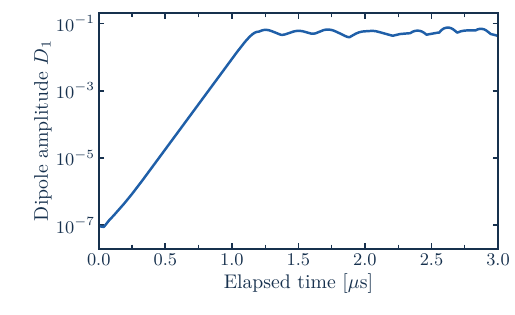}\hfill
\includegraphics[width=0.485\textwidth]{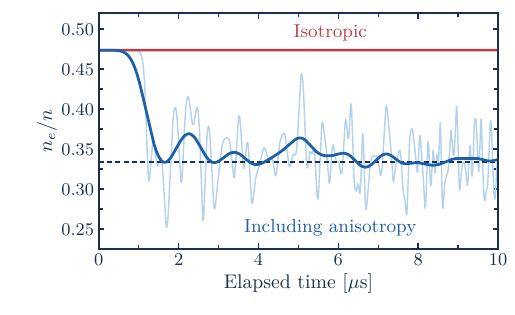}
\caption{Pair conversion at photon temperature $T=0.416\,\MeV$ during late reheating ($\Trh=0.425\,\MeV$). Left, growth of the dipole [Eq.~\eqref{eq:dipole}]. Right, the electron flavor fraction with eight directions (blue) and with imposed isotropy (red). The thick curves show Gaussian time averages with $\sigma=0.25\,\mu{\rm s}$. The dashed line marks equal flavor populations.}
\label{fig:mechanism}
\end{figure*}

We follow the evolution of the three neutrino flavors on an axially symmetric grid of eight directions. Too few directions can introduce an artificial instability~\cite{Sarikas:2012ad}. Only two angular modes enter $X_{\mathbf v}$. The monopole is independent of direction. The dipole varies as $u=\cos\theta$, where $\theta$ is the angle to the symmetry axis. For spatially uniform perturbations of an isotropic gas, our grid integrates both couplings exactly in the linearized equations. We test the nonlinear evolution with up to 64 directions.

In Fig.~\ref{fig:mechanism}, a $6\,\MeV$ scalar decays into $e^+e^-$ (52.7\%) and neutrino pairs (47.3\%) with flavor ratio $e:\mu:\tau=12:3:1$ at emission. Both calculations use normal ordering and the same initial $\nu_e$ excess. Only the dipole grows. Its amplitude is the largest off-diagonal element of the first angular moment of $\varrho$ in the propagation basis,
\begin{equation}
D_1(t)=\max_{E,\,i<j}\left|\sum_a w_a u_a\,(\varrho^{\rm prop}_{E,a}(t))_{ij}\right|,
\label{eq:dipole}
\end{equation}
where the angular weights satisfy $\sum_a w_a=1$. In each direction, the initial coherence between states $i$ and $j$ has magnitude $\epsilon\sqrt{f_i f_j}$, where $f_i$ is the occupation of state $i$. We use $\epsilon=10^{-6}$ to avoid roundoff.\footnote{Reducing $\epsilon$ to $10^{-33}$ delays conversion by $5\,\mu{\rm s}$ but barely changes the mean $n_e/n$ after conversion.} The coherences have random phases and partly cancel in the sum, giving $D_1(0)\simeq10^{-7}$.

As the dipole grows, neutrinos moving in different directions oscillate out of phase~\cite{Raffelt:2007yz} and $n_e/n$ falls toward $1/3$. Imposing isotropy excludes the dipole, so the initial excess persists. Pair conversion conserves number and energy at each momentum.

\begin{figure}[t!]
\centering
\includegraphics[width=\columnwidth]{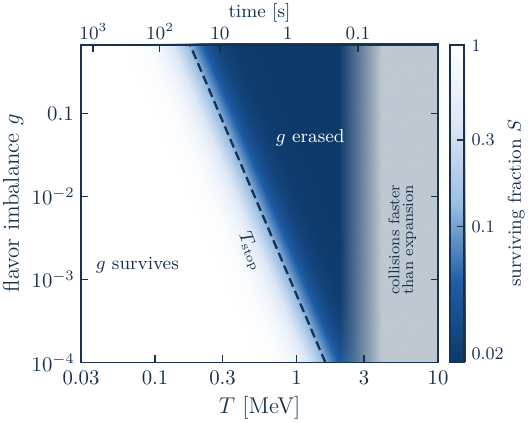}
\caption{Fraction $S$ of the initial flavor imbalance $g$ that survives pair conversion after sudden injection at photon temperature $T$. We use Eq.~\eqref{eq:leftover} with $\mu/\omega=10(T/0.16\,\MeV)^4$. The dashed line marks \Tstop of Eq.~\eqref{eq:tstop}. In gray, weak collisions outpace expansion during radiation domination. The upper axis gives cosmic time in standard cosmology.}
\label{fig:window}
\end{figure}

\phead{Equal neutrino and antineutrino spectra} A flavor instability requires a sign change in the spectrum of flavor lepton number~\cite{Fiorillo:2024pns,Fiorillo:2025kko}. Antineutrinos enter this spectrum with the opposite sign at negative vacuum frequencies. For identical neutrino and antineutrino spectra, a flavor imbalance therefore gives a crossing at zero frequency.

For sudden injection, the full imbalance is present initially. We find that the surviving fraction $S$ depends mainly on $x=g\mu/\omega$, with $\kappa/\omega\simeq\sqrt{2x}$ by Eq.~\eqref{eq:rates}. A single fit describes both late reheating and decays of subdominant relics (SuM, Fig.~\ref{S-fig:leftover})
\begin{equation}
S\equiv\frac{g_{\rm after}}{g_{\rm before}}\simeq 0.0178+\frac{0.9822}{1+(x/2.201)^{1.430}}.
\label{eq:leftover}
\end{equation}
The fit reproduces $S$ to within a factor of two in most cases. We find that pair conversion erases most of the imbalance for $x\gtrsim10$, with $S(10)\simeq0.12$ from the fit.

As the Universe cools, self-refraction weakens relative to vacuum oscillations. We define \Tstop as the photon temperature at which pair conversion begins to lose efficiency ($x=10$). Near this transition, $\mu/\omega\simeq10(T/0.16\,\MeV)^4$, so
\begin{equation}
\Tstop\simeq0.16\,\MeV\times g^{-1/4}.
\label{eq:tstop}
\end{equation}
For $g=0.1$, conversion remains efficient down to $0.3\,\MeV$ (Fig.~\ref{fig:window}). For the small $\nu_e$ excess during standard decoupling, $\Tstop\simeq1\,\MeV$~\cite{Hansen:2020vgm}.

If a relic contributes a fraction $r$ of the neutrinos to an initially flavor symmetric gas, $g\simeq r\,g_{\rm inj}$ and $\Tstop\propto r^{-1/4}$. Here, $g_{\rm inj}$ is the injected imbalance after averaging over oscillation phases.

With gradual injection, conversion can start while $g$ is still small. For the decay in Fig.~\ref{fig:mechanism}, about 10\% of the imbalance survives, compared with 1\% for sudden injection (SuM, Table~\ref{S-tab:gradual}).

Above a few MeV in radiation domination, weak collisions typically relax $g$ within a Hubble time.

\phead{Lepton flavor asymmetries} Pair conversion adds or removes equal numbers of $\nu_\alpha$ and $\bar\nu_\alpha$. It can therefore reduce $g$ while preserving $n_{\nu_\alpha}-n_{\bar\nu_\alpha}$.

We first consider the standard plasma with primordial lepton asymmetries and no relic decays, as in Refs.~\cite{Escudero:2022okz,Froustey:2024mgf,Domcke:2025lzg,Domcke:2025jiy,Tran:2026pme,Froustey:2026khi}. We evolve the spectra with the full weak collision integrals~\cite{Froustey:2024mgf}. We find crossings only between propagation states with nearly equal total populations of neutrinos and antineutrinos. For the thermal crossing also found in standard decoupling~\cite{Hansen:2020vgm}, even exchanging these populations at $1\,\MeV$ would change the $\nu_e$ density by only about $0.01\%$ (SuM, Sec.~\ref{S-sec:asym}). We therefore expect little effect on BBN from pair conversion.

Relic decays can still produce a large imbalance. A lepton asymmetry can stabilize uniform perturbations while spatially varying modes grow~\cite{Fiorillo:2024pns,Kost:2026jrk}. For electromagnetic reheating with $\xi_e=0.03$, near the BBN bound on the electron neutrino degeneracy parameter~\cite{Escudero:2022okz}, even the uniform dipole grows. Conversion removes about four fifths of the imbalance near $1\,\MeV$ (SuM, Sec.~\ref{S-sec:asym}).

\phead{Prescription for neutrino evolution solvers} Resolving millions of growth times per Hubble time [Eq.~\eqref{eq:ratios}] makes parameter scans impractical. For identical neutrino and antineutrino spectra, we use our fit.

A second calculation without pair conversion gives $g$ and $\mu/\omega=2\sqrt2\,G_F\rho_\nu/|\Delta m^2_{31}|$, where $\rho_\nu$ includes all neutrinos and antineutrinos. After each step, we add the deviations from the flavor average in that calculation, scaled by $S$ from Eq.~\eqref{eq:leftover}, to the current mean at each momentum. This preserves number and energy. After injection ends, the fit can overestimate how much of the imbalance returns as the gas cools (SuM, Sec.~\ref{S-sec:transport}). If collisions appreciably change the spectra during conversion, one must evolve both processes together.

For example, we tested the fit against the evolution for eight directions during gradual injection by the scalar in Fig.~\ref{fig:mechanism}. At $T=0.30$ and $0.42\,\MeV$, the $\nu_e$ number densities agree to about 5\% and the $n\to p$ and $p\to n$ rates to within 2.3\% (SuM, Fig.~\ref{S-fig:spectratest} and Table~\ref{S-tab:tests}). Replacing the fit by $S$ from gradual injection shifts \yp and $\mathrm{D/H}$ by less than 0.25\% in two reheating histories at fixed \neff (SuM, Sec.~\ref{S-sec:reheating}). We will release \nudsmc with this prescription as this work nears publication.

\phead{Cosmological implications} Pair conversion can affect nearly any nonstandard scenario that alters neutrino spectra above \Tstop. Unequal injection or depletion generates $g$ directly. Even for equal injection, the charged current allows $e^\pm$ to heat $\nu_e$ more than $\nu_\mu$ or $\nu_\tau$. We give two examples.

\textit{Late reheating.} A scalar $X$ dominates the energy density until it decays. Its lifetime $\tau_X$ defines the reheating temperature through $3H_{\rm rad}(\Trh)=\tau_X^{-1}$, where $H_{\rm rad}$ is the Hubble rate for equilibrium radiation with $g_*=10.75$~\cite{Akita:2026sqe}.

For decays into $e^+e^-$ or photons~\cite{Kawasaki:1999na,Kawasaki:2000en,Hannestad:2004px,deSalas:2015glj}, pair conversion reduces the $\nu_e$ excess from $e^+e^-$ annihilation. Fewer neutrons convert into protons, raising the helium abundance. For a $1\,{\rm GeV}$ scalar decaying into $e^+e^-$, the lower limit on \Trh rises from $4.9$ to $5.1\,\MeV$.

Decays of a light scalar into both $e^+e^-$ and neutrinos allow reheating temperatures ten times lower than purely electromagnetic decays~\cite{Akita:2026sqe}. The observed \neff constrains the total branching fraction into neutrinos. Without pair conversion, one can vary the branching ratio into $\nu_e\bar\nu_e$ to reproduce \yp over a broad range of \Trh.

Pair conversion largely removes this freedom. For example, at $m_X=7\,\MeV$, equal flavor populations narrow the allowed band at low \Trh by a factor of about 40, leaving a thin strip around $0.5\,\MeV$ (Fig.~\ref{fig:consequences}, left). Incomplete conversion shifts both edges by about $0.01\,\MeV$ or less in our examples (SuM, Sec.~\ref{S-sec:reheating}).

Faster expansion during scalar domination leaves more neutrons at weak freeze-out. The injected $\nu_e$ convert neutrons into protons. Only along the strip do these effects compensate. Just below it, too much helium forms, and just above it, too little.

Late reheating can deplete mainly $\nu_3$~\cite{Akita:2026sqe}, the heaviest state in normal ordering and the lightest in inverted ordering. Pair conversion spreads the deficit over all three states. The mass density then falls less in normal ordering and more in inverted ordering. In the allowed strip, inverted ordering with $\sum m_\nu\simeq0.10\,{\rm eV}$ can suppress clustering on small scales about as much as thermal neutrinos with $\sum m_\nu\simeq0.06\,{\rm eV}$ (SuM, Sec.~\ref{S-sec:reheating}).

\textit{Neutrino-dark sector equilibration.} After decoupling, neutrinos can transfer energy to a colder dark sector until the two equilibrate at temperature $T_{\rm eq}$~\cite{Giovanetti:2024orj}. If the dark sector couples only to $\nu_3$, it holds a fraction $q_{\rm eq}$ of their combined energy at equilibrium.

Cooling $\nu_e$ raises the helium abundance. Ref.~\cite{Giovanetti:2024orj} found BBN bounds down to $T_{\rm eq}\simeq100\,\keV$ for $\nu_e$ cooling, but none for $\nu_3$ alone with its 2\% electron admixture. Majorons couple in proportion to neutrino masses~\cite{Chikashige:1980ui,Escudero:2019gvw} and thus most strongly to $\nu_3$ in normal ordering.

However, cooling $\nu_3$ alone creates a flavor imbalance. Pair conversion redistributes the deficit among all three states and thus cools $\nu_e$ as well. Accounting for incomplete conversion, we find that BBN requires $q_{\rm eq}\lesssim0.4$ at $T_{\rm eq}=1\,\MeV$ (Fig.~\ref{fig:consequences}, right, and SuM, Sec.~\ref{S-sec:nu3}).

Cooling $\nu_3$ can ease the tension between cosmology and oscillation data~\cite{Farzan:2015pca,Craig:2024tky}. For normal ordering with negligible $m_1$, $q_{\rm eq}=0.9$ would reduce the mass density to a third of its thermal value. BBN excludes this for $T_{\rm eq}\gtrsim0.4\,\MeV$.

\phead{Conclusions} We find that in various nonstandard cosmological scenarios, neutrino self-refraction erases most of a large injected flavor imbalance down to photon temperatures of a few hundred keV. This largely removes the flavor composition of the injected neutrinos as a degree of freedom in cosmological predictions. Pair conversion qualitatively changes the parameter space allowed by BBN and alters how these scenarios affect the properties of cosmic neutrinos.

Well above \Tstop, pair conversion can justify the equal flavor populations assumed in Refs.~\cite{Escudero:2018mvt,Escudero:2019gzq,EscuderoAbenza:2020cmq,Escudero:2019gvw,Boehm:2013jpa,Nollett:2014lwa,Sabti:2019mhn,Boyarsky:2020dzc}. For injection below \Tstop, BBN calculations must track the surviving imbalance. For example, the $\bar\nu_e$ spectrum determines the rate of $\bar\nu_e+p\to n+e^+$~\cite{Pospelov:2010cw,Chen:2024cla,Ovchynnikov:2026xcr}. Calculations that omit pair conversion, such as those in Refs.~\cite{Escudero:2025kej,Gariazzo:2019gyi,Akita:2020szl,Froustey:2020mcq,Bennett:2020zkv,Ovchynnikov:2024xyd,Ihnatenko:2025kew,Kawasaki:1999na,Kawasaki:2000en,Hannestad:2004px,Ichikawa:2005vw,deSalas:2015glj,Hasegawa:2019jsa,Hasegawa:2020ctq,Barbieri:2025moq,Akita:2026sqe,Dolgov:2000jw,Sabti:2020yrt,Mastrototaro:2021wzl,Rasmussen:2021kbf,Ovchynnikov:2024rfu,Akita:2026xwu,Akita:2026gee}, can overestimate the surviving imbalance for injection well above \Tstop.

Primordial lepton asymmetries need not prevent pair conversion after injection. Without injection, we expect little effect on BBN.

\section*{Acknowledgements}
The author thanks Julien Froustey for careful reading of the manuscript. The author received support from the European Union's Horizon Europe research and innovation programme under the Marie Sk{\l}odowska-Curie grant agreement No.~101204216. Claude (Anthropic) and ChatGPT (OpenAI) provided technical assistance. The author takes full responsibility for the results.

\AddToHook{env/thebibliography/begin}{\microtypesetup{expansion=true}}
\bibliography{refs}

\clearpage
\onecolumngrid
\begin{center}\textbf{\large Supplemental Material}\end{center}
\setcounter{equation}{0}
\setcounter{figure}{0}
\setcounter{table}{0}
\setcounter{section}{0}
\setcounter{secnumdepth}{1}
\renewcommand{\thesection}{S\arabic{section}}
\renewcommand{\theequation}{S\arabic{equation}}
\renewcommand{\thefigure}{S\arabic{figure}}
\renewcommand{\thetable}{S\arabic{table}}
\renewcommand{\theHsection}{S\arabic{section}}
\renewcommand{\theHequation}{S\arabic{equation}}
\renewcommand{\theHfigure}{S\arabic{figure}}
\renewcommand{\theHtable}{S\arabic{table}}

We calculate how much of the flavor imbalance from relic decays survives pair conversion. We test the prescription for neutrino evolution solvers by comparing the resulting spectra and weak rates with those computed for eight directions. We also study primordial asymmetries with and without injection and derive the bounds in Fig.~\ref{fig:consequences}. Numbers without the prefix S refer to the Letter.

\section{Neutrino spectra from decays}
\label{S-sec:scenarios}

The decays in Table~\ref{S-tab:scenarios} populate the neutrino flavors unequally, either directly or through preferential heating of $\nu_e$ by $e^\pm$. We use the flavor imbalance
\begin{equation}
g=\max_\alpha\left|\frac{n_\alpha}{n}-\frac13\right|,
\label{S-eq:g}
\end{equation}
where $n_\alpha$ is the combined number density of neutrinos and antineutrinos of flavor $\alpha$ and $n=\sum_\alpha n_\alpha$. In late reheating, the decaying scalar $X$ dominates the energy density. Its lifetime $\tau_X$ defines the reheating temperature through $\tau_X^{-1}=3H_{\rm rad}(\Trh)$, where $H_{\rm rad}$ is the expansion rate for equilibrium radiation with $g_*=10.75$~\cite{Akita:2026sqe}. In mixed reheating, $X$ decays into both $e^+e^-$ and neutrino pairs~\cite{Akita:2026sqe}. We also consider purely electromagnetic (EM) decays. The subdominant relics decay during radiation domination.

We use \nudsmc~\cite{Ovchynnikov:2024rfu,Ihnatenko:2025kew,Akita:2026xwu} to compute the spectra without pair conversion, averaging over oscillation phases~\cite{Froustey:2020mcq}. The transport gives flavor occupations $f_\alpha$ in each energy bin. To recover the occupations $f_i$ of the propagation states, we solve
\begin{equation}
f_\alpha=\sum_i |V_{\alpha i}^{\rm tr}|^2 f_i,\qquad
0\leq f_i\leq1,\qquad \sum_i f_i=\sum_\alpha f_\alpha .
\end{equation}
We evaluate the mixing matrix $V^{\rm tr}$ used in transport at each bin center and minimize the squared residuals in $f_\alpha$. Because the mixing angles vary with energy, we then combine bins, summing the populations of each state. We use the eigenvectors of $\Omega_E$ in Eq.~\eqref{S-eq:qke} at the energy of each group.

For these decay spectra, we use the same real mixing matrix and normal ordering in transport and in the angular evolution, with
\begin{equation}
(\sin^2\theta_{12},\sin^2\theta_{23},\sin^2\theta_{13})=(0.297,0.425,0.0215),\qquad
(\Delta m^2_{21},\Delta m^2_{31})=(7.37\times10^{-5},2.56\times10^{-3})\,{\rm eV}^2 .
\end{equation}

\section{Growth and saturation of pair conversion}
\label{S-sec:conversion}

We compare the growth of flavor coherences after sudden injection and during a decay. Neglecting cosmological redshift on this time scale, we solve the quantum kinetic equations for neutrinos of energy $E$ moving along $\mathbf v$~\cite{Sigl:1993ctk}
\begin{equation}
\begin{aligned}
i\,\partial_t\varrho_{E,\mathbf v}&=\big[\Omega_E+X_{\mathbf v},\,\varrho_{E,\mathbf v}\big]+i\,\mathcal C_{E,\mathbf v},\\
X_{\mathbf v}&=\sqrt2\,G_F\!\int\! d\Gamma'\,(1-\mathbf v\cdot\mathbf v')\,(\varrho'-\bar\varrho'),
\end{aligned}
\label{S-eq:qke}
\end{equation}
where $\varrho$ is the flavor density matrix, $\bar\varrho$ is the transposed antineutrino density matrix~\cite{Hannestad:2006nj}, and $\mathcal C$ describes collisions. The integral uses $d\Gamma=d^3p/(2\pi)^3$. The propagation states diagonalize the sum $\Omega_E$ of the vacuum and thermal terms. For antineutrinos, the vacuum and thermal terms change sign in this convention.

\paragraph*{Separation of time scales.} The characteristic growth rate depends on the self-refraction strength $\mu$ and the vacuum oscillation frequency $\omega$ at the mean neutrino energy $\langle E\rangle$,
\begin{equation}
\mu=\sqrt2\,G_F\,n,\qquad \omega=\frac{|\Delta m^2_{31}|}{2\langle E\rangle},\qquad \kappa\simeq\sqrt{2g\,\omega\mu}.
\label{S-eq:rates}
\end{equation}
Averaging $1-\mathbf v\cdot\mathbf v^{\prime}$ over the azimuth gives $1-uu^{\prime}$, where $u=\cos\theta$ and $\theta$ is the angle to the symmetry axis. The monopole perturbation is independent of direction and the dipole perturbation is proportional to $u$. For each spectrum, we use the larger of their two growth rates from the linearized equations. In Fig.~\ref{fig:mechanism}, only the dipole grows.

Table~\ref{S-tab:scenarios} uses $H_{\rm rad}=1.66\sqrt{10.75}\,T^2/M_{\rm Pl}$ and $\Gamma_{\rm coll}=1.3\,G_F^2 T^4 E$ at $E=3.15T$ for EM reheating and $E=\max(m_X/2,3.15T)$ for direct injection. For all 90 spectra, 76 growth times take less than 0.5\% of a mean collision time. During mixed reheating they take less than 0.4\% of a Hubble time even including the scalar energy density.

\begin{table}[t!]
\begin{ruledtabular}
\begin{tabular}{lcccccc}
Scenario & $m_X$ [MeV] & Decay epoch & $B_{\nu}$ & Flavor at emission & $\min\,\kappa/H_{\rm rad}$ & $\min\,\kappa/\Gamma_{\rm coll}$\\\hline
Mixed late reheating & 6 & $\Trh=0.425\,\MeV$ & 0.473 & $12:3:1$ & \multirow{3}{*}{$2.5\times10^6$} & \multirow{3}{*}{$7.4\times10^4$}\\
Mixed late reheating & 9 & $\Trh=0.413\,\MeV$ & 0.481 & $\nu_e$ only & & \\
Mixed late reheating & 11.25 & $\Trh=1.05\,\MeV$ & 0.478 & $\nu_\mu$ only & & \\
EM late reheating & 20 & $\Trh=2$, 3, $5\,\MeV$ & 0 & none & $2.3\times10^6$ & $1.3\times10^5$\\
Relic & 10 & $\tau_X=1.38\,{\rm s}$ & 0.49 & $\nu_e$ or $\nu_\tau$ & $5.0\times10^6$ & $4.9\times10^5$\\
Relic & 1000 & $\tau_X=0.079$, $0.70\,{\rm s}$ & 1 & $\nu_e$ or $\nu_\tau$ & $6.7\times10^5$ & $1.6\times10^4$\\
\end{tabular}
\end{ruledtabular}
\caption{Decay scenarios and smallest ratios of the growth rate $\kappa$ to the reference expansion and collision rates for the spectra in Fig.~\ref{S-fig:leftover}. Here, $B_\nu$ is the branching fraction into neutrino pairs of energy $m_X/2$ per particle, with flavors in the order $e:\mu:\tau$. The remaining decays produce $e^+e^-$. The subdominant relics contribute 1\% of the radiation energy density at $20\,\MeV$.}
\label{S-tab:scenarios}
\end{table}

\paragraph*{Angular evolution.} We solve Eq.~\eqref{S-eq:qke} at fixed photon temperature without collisions. We use up to 20 energy bins and eight directions from Gauss-Legendre quadrature in the cosine of the polar angle. In the propagation basis, the initial off-diagonal elements have magnitudes $10^{-6}\sqrt{f_i f_j}$ and independent random phases for each energy, direction, and pair of states. Antineutrinos have the conjugate phases.

We use the Runge-Kutta method of fourth order with step $0.05/(\max_E\|\Omega_E\|+\mu)$, where the norm is the largest absolute eigenvalue. Without a source or collisions, the trace and purity of each matrix are conserved. The total number and the weighted sum of purities drift by less than one part in $10^{9}$.

\paragraph*{Sudden injection.} We start with the full imbalance and evolve the density matrices for 100 to 1500 growth times. We obtain $g_{\rm after}$ by averaging populations over directions and the second half of the evolution. The Gaussian average in Fig.~\ref{fig:mechanism} is only for display.

\begin{figure*}[t!]
\centering
\includegraphics[width=0.337\textwidth]{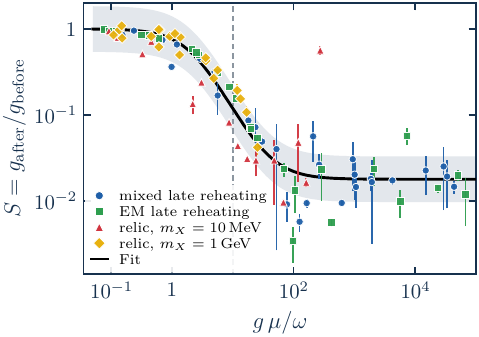}\hfill
\includegraphics[width=0.337\textwidth]{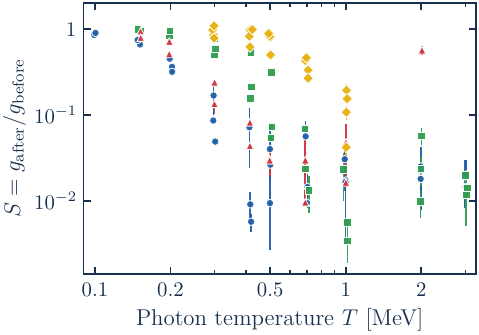}\hfill
\includegraphics[width=0.30\textwidth]{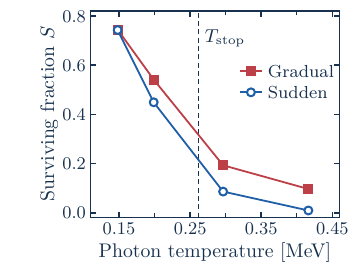}
\caption{Surviving fraction $S$ of the flavor imbalance. Left and center, sudden injection for the scenarios of Table~\ref{S-tab:scenarios}. Points and bars show the mean and range of $S$ for two sets of initial phases. In the left panel, the black curve gives Eq.~\eqref{S-eq:leftover}, the band shows the root mean square scatter in $\ln S$, and the dashed line marks $x=10$. Right, sudden and gradual injection during mixed reheating with $m_X=6\,\MeV$. The dashed line marks \Tstop for $g=0.14$.}
\label{S-fig:leftover}
\end{figure*}

We average the surviving fraction $S$ over two sets of initial phases per spectrum. Fitting $\ln S$ for 90 spectra with $x=g\mu/\omega>0.05$ gives
\begin{equation}
S=\frac{g_{\rm after}}{g_{\rm before}}\simeq 0.0178+\frac{0.9822}{1+(x/2.201)^{1.430}},\qquad x=\frac{g\mu}{\omega}.
\label{S-eq:leftover}
\end{equation}
At $x=10$, about 12\% of the imbalance survives. Near this transition, $\mu/\omega\simeq10\,(T/0.16\,\MeV)^4$. Setting $x=10$ gives the photon temperature at which pair conversion begins to lose efficiency,
\begin{equation}
T_{\rm stop}\simeq0.16\,\MeV\times g^{-1/4}.
\label{S-eq:tstop}
\end{equation}
For $10/3<x<30$, the coefficient of $g^{-1/4}$ ranges from 0.15 to $0.19\,\MeV$ across the spectra in Fig.~\ref{S-fig:leftover}.

The largest deviation from the fit at $x>10$ occurs near $T=2\,\MeV$ for a $10\,\MeV$ relic decaying into $\nu_\tau\bar\nu_\tau$. Extending the evolution from 100 to 600 growth times reduces $S$ from 56\% to 3.5\%. Refitting changes $S(10)$ by less than 0.001.

\paragraph*{Gradual injection.} During a decay, conversion can start while the imbalance is still small. To isolate the effect of the injection time, we keep the total occupation at each energy fixed. Starting from $\langle f\rangle=\sum_i f_i/3$ in every state, we add $(f_i-\langle f\rangle)/t_{\rm inj}$ to its evolution for a time $t_{\rm inj}$. We define $\kappa$ using the full injected imbalance. For both injection histories in Table~\ref{S-tab:gradual}, we average the flavor populations over $750<\kappa(t-t_{\rm inj})\leq1500$, with $t_{\rm inj}=0$ for sudden injection.

\begin{table}[t!]
\begin{ruledtabular}
\begin{tabular}{lccc}
Scenario & $T$ [MeV] & Sudden & Gradual\\\hline
Mixed late reheating, $6\,\MeV$ & 0.30 & 8.6\% & 19.3\%\\
Mixed late reheating, $6\,\MeV$ & 0.42 & 0.9\% & 9.6\%\\
Relic, $10\,\MeV$, $\nu_\tau$ & 0.30 & 13.4\% & 14.2\%\\
EM late reheating, $\Trh=3\,\MeV$ & 0.30 & 58.1\% & 64.7\%\\
\end{tabular}
\end{ruledtabular}
\caption{Fraction of the flavor imbalance that survives sudden and gradual injection, for eight directions, averaged over two sets of initial phases. Gradual injection lasts $10^4/\kappa$.}
\label{S-tab:gradual}
\end{table}

More of the imbalance survives gradual injection near \Tstop (Table~\ref{S-tab:gradual}). For gradual injection by the $6\,\MeV$ scalar at $T=0.42\,\MeV$, 6 to 10\% survives with 8, 16, or 32 directions. We find a similar fraction with 64 directions and a shorter injection time of $3000/\kappa$.

\paragraph*{Collisions and expansion.} To estimate their effect during injection, we add damping of the off-diagonal elements at $(\Gamma_\alpha+\Gamma_\beta)/2$, with $\Gamma_\alpha\propto E$ and $\Gamma_e=2\Gamma_\mu=2\Gamma_\tau$. To approximate redshift, we multiply $\Omega_E$ by $a$ and the self-refraction term by $a^{-3}$, with $a=\exp(Ht)$.

For the $6\,\MeV$ scalar at both temperatures in Table~\ref{S-tab:gradual}, increasing $\Gamma_e(3.15T)/\kappa$ to $2\times10^{-4}$ and $H/\kappa$ to $10^{-5}$ changes $S$ by at most five percentage points.

\section{Flavor populations and weak rates in transport}
\label{S-sec:transport}

For identical neutrino and antineutrino spectra, we use the same surviving fraction at every momentum. We denote occupations evolved without pair conversion by $f_\alpha^{\rm u}$. After each step, we set
\begin{equation}
 f_\alpha^{\rm new}=\langle f\rangle+S(x)\big(f_\alpha^{\rm u}-\langle f^{\rm u}\rangle\big),\qquad
 x=g^{\rm u}\frac{2\sqrt2\,G_F\rho_\nu^{\rm u}}{|\Delta m_{31}^2|}.
 \label{S-eq:transport}
\end{equation}
Here, brackets denote flavor averages and $\rho_\nu^{\rm u}$ includes all neutrinos and antineutrinos. This preserves the total occupation at each momentum and avoids reducing the same imbalance repeatedly. In \nudsmc, we reassign propagation states in each bin of comoving energy, preserving particle energies and weights and enforcing Pauli exclusion.

\begin{figure*}[t!]
\centering
\includegraphics[width=0.485\textwidth]{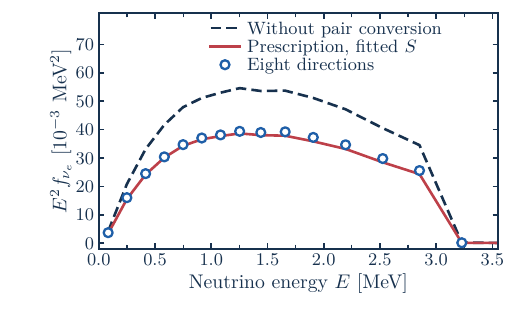}\hfill
\includegraphics[width=0.485\textwidth]{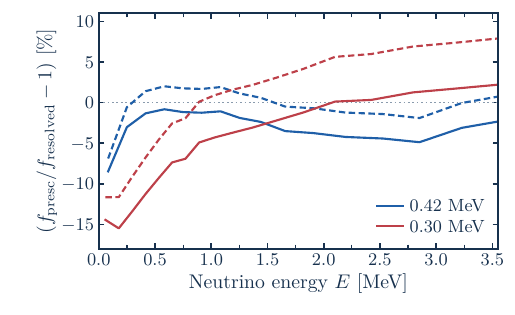}
\caption{Electron neutrino spectra for gradual injection by the $6\,\MeV$ scalar, averaged over two sets of initial phases. Left, the occupation weighted by squared neutrino energy $E$ in the plasma frame at $T=0.42\,\MeV$. Circles give the solution of Eq.~\eqref{S-eq:qke} with eight directions, the dashed line omits pair conversion, and the red line uses Eq.~\eqref{S-eq:transport} with $S$ from Eq.~\eqref{S-eq:leftover}. Right, fractional error in the occupation using $S$ from the fit (solid) or from gradual injection (dashed).}
\label{S-fig:spectratest}
\end{figure*}

Fig.~\ref{S-fig:spectratest} tests Eq.~\eqref{S-eq:transport} against the evolution for eight directions. Using $S$ from gradual injection isolates the error from neglecting its momentum dependence. With the fit for sudden injection, we underestimate the $\nu_e$ density by at most 5.1\% in these examples. The error reaches 15.5\% in individual energy bins.

For thermal $e^\pm$, we compute the Born rates $\lambda_{n\to p}$ and $\lambda_{p\to n}$ from the $\nu_e$ and $\bar\nu_e$ spectra. The net rate of change of the neutron fraction $X_n$ is
\begin{equation}
 R=(1-X_n)\lambda_{p\to n}-X_n\lambda_{n\to p}.
\end{equation}
We compare the error in $R$ with the change due to equalizing the flavor populations at the same photon temperature (Table~\ref{S-tab:tests}).

\begin{table}[t!]
\begin{ruledtabular}
\begin{tabular}{lcccc}
$T$ [MeV] & $S$ used & $\lambda_{n\to p}$ & $\lambda_{p\to n}$ & $R$\\\hline
0.42 & Fit for sudden injection & 1.75\% & 2.30\% & 8.02\%\\
0.42 & Gradual injection & 0.28\% & 0.81\% & 0.75\%\\
0.30 & Fit for sudden injection & 1.20\% & 0.47\% & 7.69\%\\
0.30 & Gradual injection & 1.15\% & 3.94\% & 5.23\%\\
\end{tabular}
\end{ruledtabular}
\caption{Errors in the weak rates for the spectra in Fig.~\ref{S-fig:spectratest}. We normalize each absolute error to the corresponding rate for eight directions, except for $R$ at $X_n=0.20$, where we use $|R(S=1)-R(S=0)|$.}
\label{S-tab:tests}
\end{table}

\paragraph*{After injection ends.} As neutrinos redshift, $x\propto a^{-4}$, so Eq.~\eqref{S-eq:transport} restores the original imbalance as $S$ approaches unity. We test this prediction with the spectra of the $6$ and $9\,\MeV$ scalars at $0.30\,\MeV$, rescaled to $x=16$. We double $a$ over 1500 initial growth times without further injection or collisions. This accelerated expansion brings $x$ to 1. We then average over the second half of 1500 growth times at fixed density. With eight directions, about 30\% of the imbalance survives for both scalars, compared with 72\% for fresh injection of the same redshifted spectra. Halving the expansion rate gives a similar result.

To estimate the effect of partial recovery for fixed branching ratios, we replace $S$ in Eq.~\eqref{S-eq:transport} with $(2S_0+S)/3$. For the case of no recovery, we initialize $S_0=S$. When $g^{\rm u}$ grows, we add $S\,\Delta g^{\rm u}$ to $S_0 g^{\rm u}$. Otherwise, we keep $S_0$ fixed. This interpolation gives $[2S(16)+S(1)]/3\simeq0.30$ for the test above. If $x$ falls only to 4, it gives 15\% for the $6\,\MeV$ scalar, compared with 31\% from the angular evolution.

\section{Lepton flavor asymmetries}
\label{S-sec:asym}

The flavor imbalance $g$ depends on the sum of the neutrino and antineutrino densities of each flavor. The lepton flavor asymmetry is proportional to their difference,
\begin{equation}
 L_\alpha=\frac{n_{\nu_\alpha}-n_{\bar\nu_\alpha}}{T_{\rm cm}^3},
 \qquad 6L_\alpha=\left(\frac{T_\nu}{T_{\rm cm}}\right)^3
 \left(\xi_\alpha+\frac{\xi_\alpha^3}{\pi^2}\right)
 \quad\text{for thermal spectra},
\end{equation}
where $T_{\rm cm}$ is the comoving temperature~\cite{Froustey:2026khi} and $\xi_\alpha=\mu_{\nu_\alpha}/T_\nu$. Pair conversion preserves this difference. Oscillations can redistribute lepton number among flavors~\cite{Dolgov:2002ab,Froustey:2024mgf}.

\paragraph*{Primordial asymmetries alone.} We follow the evolution of the primordial asymmetries of Ref.~\cite{Froustey:2024mgf}, with $\sum_\alpha L_\alpha=0$ and $L_\mu=-k L_e$ initially. From $6.5$ to $1\,\MeV$, we include isotropic self-refraction and the full weak collision integrals for neutrinos and antineutrinos, averaging over oscillation phases. We search for crossings between propagation states in normal ordering.

We find crossings only between states with nearly equal total populations of neutrinos and antineutrinos (Table~\ref{S-tab:primordial}). For $6L_e=0.4$ and $k=0.30$, a brief crossing occurs when the lepton asymmetries of the two states coincide.

\begin{table}[t!]
\begin{ruledtabular}
\begin{tabular}{ccl}
Initial $6L_e$ & $k$ & Crossing between propagation states\\\hline
0.4 & 0.42, 0.54 & None\\
0.4 & 0.30 & Brief, with a relative population difference of order $10^{-3}$\\
0.1 & 0.42 & Thermal, with a relative population difference of order $10^{-4}$ near BBN\\
\end{tabular}
\end{ruledtabular}
\caption{Primordial asymmetries without injection. The populations include neutrinos and antineutrinos.}
\label{S-tab:primordial}
\end{table}

For $k=0.42$, little electron neutrino asymmetry survives to BBN~\cite{Froustey:2024mgf,Froustey:2026khi}. At $6L_e=0.1$, the thermal excess of electron neutrinos produces a crossing as in standard decoupling~\cite{Hansen:2020vgm}. Near $1\,\MeV$, the instability grows faster than the Universe expands. Even exchanging the populations at fixed asymmetry would change the electron neutrino density by only about one part in $10^4$.

\paragraph*{Unequal injection in an asymmetric gas.} The asymmetry contributes to the potential in Eq.~\eqref{S-eq:qke}~\cite{Esteban-Pretel:2007jwl}. We impose an asymmetry on the injected spectrum using the vacuum mixing matrix $U$,
\begin{equation}
 \xi_i=\xi_e\frac{|U_{ei}|^2}{\sum_j |U_{ej}|^4},\qquad
 f_i^{\nu,\bar\nu}=\frac{f_i}{f_i+(1-f_i)e^{\mp\xi_i}}.
\end{equation}
We average over oscillation phases and solve for a stationary background including self-refraction. For perturbations $\propto\exp[i(k_z z-\Omega t)]$, we integrate over the continuum of directions before solving the dispersion relation for $\kappa={\rm Im}\,\Omega>0$~\cite{Sarikas:2012ad}.

\begin{table}[t!]
\begin{ruledtabular}
\begin{tabular}{lcccc}
Scenario & $g$ & $\xi_e$ & $\kappa/H_{\rm rad}$ & Wavelength [m]\\\hline
Mixed reheating, $m_X=6\,\MeV$ & 0.118 & 0.10 & $1.8\times10^7$ & 36\\
EM reheating, $\Trh=3\,\MeV$ & 0.022 & 0.10 & $1.9\times10^6$ & 21\\
EM reheating, $\Trh=5\,\MeV$ & 0.0046 & 0.03 & $9.0\times10^5$ & 48\\
\end{tabular}
\end{ruledtabular}
\caption{Examples of growing perturbations at $T\simeq1\,\MeV$ when the spatially uniform modes are stable. We quote the flavor imbalance $g$ before adding the asymmetry. The wavelengths are $2\pi/|k_z|$.}
\label{S-tab:asymlin}
\end{table}

A lepton asymmetry can stabilize the spatially uniform gas while modes of finite wavelength grow (Table~\ref{S-tab:asymlin}). Linear growth alone leaves the final imbalance undetermined.

For EM reheating with $\Trh=3\,\MeV$ and $\xi_e=0.03$, the spatially uniform dipole itself grows. We evolve the neutrino and antineutrino density matrices separately for eight directions at $T=0.98\,\MeV$ and average the populations over $300<\kappa t\leq600$.

With two different sets of initial phases, 13\% and 22\% of the original flavor imbalance survive. Without the asymmetry, about one percent survives.

\section{Late reheating}
\label{S-sec:reheating}

We compute the BBN bounds on late reheating for equal flavor populations and estimate how incomplete conversion shifts them. For both applications we use the BBN network of Ref.~\cite{Akita:2026xwu} and the nuclear rates of \textsc{Primat}~\cite{Pitrou:2018cgg}.

We use the scalar abundance and the BBN and CMB likelihood of Ref.~\cite{Akita:2026sqe} with the same transport settings. For the blue region in Fig.~\ref{fig:consequences}, we impose equal flavor populations in \nudsmc and profile over the branching fraction into $e^+e^-$ and the baryon density. For EM decays, we average the neutrino spectra of Ref.~\cite{Akita:2026sqe} over flavors before computing the abundances.

The lower limit on \Trh uses $\Delta\chi^2=4$ relative to the best fit at each mass. The joint region in Fig.~\ref{fig:consequences} (left) uses $\Delta\chi^2\leq5.99$ relative to the global best fit.

\begin{table}[t!]
\begin{ruledtabular}
\begin{tabular}{lcc}
Decays of $X$ & $m_X$ & Increase in the lower limit on \Trh\\\hline
$e^+e^-$ and neutrinos & 5 to $15\,\MeV$ & $+26$ to $+39\%$\\
$e^+e^-$ & $5\,\MeV$ to $10\,{\rm GeV}$ & $+4$ to $+7\%$\\
Photons & $0.28$ to $10\,{\rm GeV}$ & $+3.5$ to $+5\%$\\
\end{tabular}
\end{ruledtabular}
\caption{Increase in the lower limit on \Trh when pair conversion equalizes the flavor populations. For $e^+e^-$, we compare the two calculations on the same mass and temperature grid with the same smoothing. For the other channels, we compare with Ref.~\cite{Akita:2026sqe}.}
\label{S-tab:reheating}
\end{table}

\paragraph*{Incomplete conversion.} A surviving excess of $\nu_e$ lowers $\yp$ and allows slightly lower reheating temperatures. For the two examples in Table~\ref{S-tab:edge}, we compute $S$ for gradual injection at five photon temperatures from $0.15$ to $0.70\,\MeV$. We interpolate $\ln S$ linearly in $\ln T$ and keep the endpoint values outside this interval.

We recompute the abundances using Eq.~\eqref{S-eq:transport} at fixed plasma and expansion histories. We repeat the likelihood analysis with the same shifts in $\yp$ and $\mathrm{D/H}$ at every grid point for that mass, keeping \neff fixed.

\begin{table}[t!]
\begin{ruledtabular}
\begin{tabular}{lcccc}
$m_X$ [MeV] & $\Delta\yp$ & $\Delta(\mathrm{D/H})$ & Lower limit for $g=0$ [MeV] & Estimated change\\\hline
$6$ & $-0.00282$ & $-1.70\times10^{-7}$ & 0.498 & $-1.5\%$\\
$9$ & $-0.00274$ & $-1.72\times10^{-7}$ & 0.538 & $-2.3\%$\\
\end{tabular}
\end{ruledtabular}
\caption{Effect of incomplete conversion on the lower limit on \Trh. We compute the shifts from equal flavor populations at the reheating temperatures in Table~\ref{S-tab:scenarios}, both below the corresponding limits. The last column includes both abundance shifts.}
\label{S-tab:edge}
\end{table}

Replacing $S$ from gradual injection by the fit changes \yp and $\mathrm{D/H}$ by less than 0.25\% and the estimated lower limits by less than 0.4\%.

For $m_X=7\,\MeV$, either set of shifts in Table~\ref{S-tab:edge} lowers the estimated limit from $0.493$ to $0.485\,\MeV$. At the joint likelihood threshold in Fig.~\ref{fig:consequences}, both edges of the strip move by at most $0.011\,\MeV$.

We repeat the test with the fit and partial recovery (Sec.~\ref{S-sec:transport}) at $m_X=7\,\MeV$, $\Trh=0.517\,\MeV$, and $B_\nu\simeq0.5$. Both edges move down for flavor ratios $87:9.25:3.75$ and up for pure $\nu_\mu$ injection. All shifts are below $0.005\,\MeV$.

\paragraph*{Relic neutrino masses.} Without pair conversion, the $6\,\MeV$ scalar in Table~\ref{S-tab:scenarios} depletes mainly $\nu_3$~\cite{Akita:2026sqe}. For a negligible lightest mass, $\sum_i m_i n_i$ falls to 33\% of its thermal value in normal ordering and 87\% in inverted ordering. With equal populations, it falls to 58\% for either ordering at an allowed point with $m_X=9\,\MeV$, $\Trh=0.55\,\MeV$, and branching fraction 0.53 into $e^+e^-$.

At fixed matter density, \textsc{class}~\cite{Blas:2011rf} gives nearly the same suppression of power at $k=1\,h\,{\rm Mpc}^{-1}$ relative to massless neutrinos for this example with inverted ordering and for thermal neutrinos with normal ordering. The difference is 0.1 percentage points.

\section{Cooling of neutrinos by a dark sector}
\label{S-sec:nu3}

We use the BBN likelihood of Ref.~\cite{Giovanetti:2024orj}, profiling over the baryon density. With $g_d$ effective degrees of freedom, the dark sector acquires a fraction $q$ of its combined energy with $\nu_3$ in the absence of conversion,
\begin{equation}
 q=q_{\rm eq}\left[1-e^{-(T_{\rm eq}/T_{\nu0})^{10/3}}\right],\qquad
 q_{\rm eq}=\frac{g_d}{g_d+7/4},
\end{equation}
where $T_{\nu0}$ is the neutrino temperature without the dark sector. Pair conversion leaves the definition of $q_{\rm eq}$ unchanged. 

\paragraph*{Timing of conversion.} We first average the spectra over mass states just before BBN, after cooling. Even in this limit, the observed helium abundance excludes the region allowed only because $\nu_3$ has a small electron admixture (Table~\ref{S-tab:nu3}). If conversion remains efficient throughout cooling, we approximate the neutrinos by a common temperature and allow only $\nu_3$ to transfer energy to the dark sector. Pair conversion alone need not make the spectra thermal.

\begin{table}[t!]
\begin{ruledtabular}
\begin{tabular}{lcc}
Description & $\Delta\chi^2$ & $\yp$\\\hline
$\nu_3$ alone~\cite{Giovanetti:2024orj} & 0.2 to 6.2 & 0.247 to 0.253\\
Electron content $1/3$~\cite{Giovanetti:2024orj} & 6.3 to 55 & 0.253 to 0.267\\
$g=0$ at BBN & 6.4 to 55 & 0.253 to 0.267\\
Conversion during cooling & 9.1 to 226 & 0.254 to 0.289\\
Gradual conversion & 6.1 to 12.0 & 0.253 to 0.256\\
\end{tabular}
\end{ruledtabular}
\caption{BBN predictions for points allowed for cooling of $\nu_3$ alone but excluded for a state with electron content $1/3$ at $2\sigma$ ($\Delta\chi^2=6.18$). Each description uses its own best fit except the last row, which uses the $\nu_3$ reference and the four points nearest the boundary.}
\label{S-tab:nu3}
\end{table}

\paragraph*{Gradual cooling.} For four points near the boundary, we solve Eq.~\eqref{S-eq:qke} with thermal spectra in the mass basis, normal ordering, and $|U_{e3}|^2=0.02195$~\cite{Esteban:2024eli}. We assume the same fraction of the number and energy deficits survives. At each temperature we multiply the deficit $1-(T_3/T_{12})^4$ computed without conversion by this fraction. Total neutrino energy then fixes the temperatures $T_3$ of $\nu_3$ and $T_{12}$ of the other two states.

For each point, we take the largest surviving fraction over phases and injection times $t_{\rm inj}\geq10^3/\kappa$, assuming no conversion at the lowest photon temperature for $T_{\rm eq}=1\,\MeV$. BBN excludes three of the four points. For Fig.~\ref{fig:consequences}, we interpolate the maximum over all four points at each photon temperature from $0.2$ to $1\,\MeV$, using constant values beyond the endpoints.

To test partial recovery, we apply the interpolation of Sec.~\ref{S-sec:transport} to the deficit. The upper limit on $q_{\rm eq}$ tightens from 0.40 to 0.37 at $T_{\rm eq}=1\,\MeV$ and from 0.69 to 0.58 at $0.5\,\MeV$.

\end{document}